\documentclass[aps,prx,twocolumn,superscriptaddress,10pt,longbibliography,floatfix]{revtex4-2}
\usepackage[T1]{fontenc}
\usepackage{lmodern,microtype}
\usepackage{amsmath,amssymb,amsthm}
\usepackage{graphicx}
\usepackage{xcolor}
\usepackage{tikz}
\usetikzlibrary{arrows.meta,decorations.pathmorphing}
\usepackage[ruled,vlined]{algorithm2e}
\usepackage[colorlinks=true,allcolors=blue]{hyperref}
\newtheorem{theorem}{Theorem}[section]
\newtheorem{lemma}[theorem]{Lemma}
\DeclareMathOperator{\Tr}{Tr}
\newcommand{\ket}[1]{\lvert #1\rangle}
\newcommand{\bra}[1]{\langle #1\rvert}
\newcommand{\braket}[2]{\langle #1\mid #2\rangle}
\newcommand{\ketbra}[2]{\lvert #1\rangle\!\langle #2\rvert}

\begin{document}
\title{Quantum Private Queries in Entanglement Routing Protocols}
\author{S. F. E. Oliviero}
\affiliation{Freie Universit\"at Berlin, Arnimallee 14, 14195 Berlin, Germany}
\author{S. Onofri}
\affiliation{Scuola Normale Superiore, Piazza dei Cavalieri 7, I-56126 Pisa, Italy}
\author{V. Giovannetti}
\affiliation{NEST, Scuola Normale Superiore and Istituto Nanoscienze-CNR, Piazza dei Cavalieri 7, I-56126 Pisa, Italy}
\begin{abstract}

Quantum networks can connect users without direct links by distributing entanglement through intermediate nodes. These nodes, however, may learn the intended destination when a connection is requested. Here we introduce a quantum-private-query protocol that establishes Bell pairs with a chosen client through an untrusted router or repeater while making attempts to learn the destination detectable. The protocol uses two plain queries and one superposed query in a secret order, testing one plain reply and retaining the other as output. We show that, for each destination, the probability of accepting Bell pairs that fail an ideal-state test is at most three times the rejection probability. For a uniformly chosen destination, we also bound the acceptance-weighted trace distance between the accepted destination--node state and a destination-independent product state by $O(\varepsilon^{1/4})$, where $\varepsilon$ is the overall rejection probability. Both guarantees hold against arbitrary coherent attacks across the three calls with trusted endpoints and destination-private classical verification.

\end{abstract}
\maketitle

Quantum communication can provide security without relying on assumptions about an eavesdropper's computational power. An unknown quantum state cannot, in general, be copied perfectly \cite{Wootters1982single}, and attempts to extract information can change them. Quantum key distribution (QKD) exploits these properties to allow two parties to establish a shared secret key while checking for possible eavesdropping \cite{BennettBrassard84,PortmannRenner2022}.

Beyond two parties, quantum communication can connect multiple users in a network, allowing them to exchange quantum states and share entanglement~\cite{Kimble2008,VanMeter2014,Wehner2018,Pompili2021}. A direct connection is not always possible, and users may therefore rely on intermediate nodes. Such nodes can form a route through the network~\cite{VanMeter2014,Pant2019,Lee2022}, while quantum repeaters join shorter entangled connections through entanglement swapping~\cite{Zukowski1993,Briegel1998,Dur1999,Sangouard2011}. Communication can thus involve nodes other than the communicating parties.

Beyond the secrecy of transmitted information, quantum networks raise another question: who is communicating with whom? One example is anonymous conference key agreement, where a group of users establishes a shared secret key while keeping the identities of the participants private~\cite{briegel2009measurement,deJong2023}. More generally, anonymous communication can be achieved using shared entanglement~\cite{Christandl2005,Unnikrishnan2019,Yang2016,Li2024quantum} or classical communication protocols, including schemes that rely on keys established through QKD~\cite{BroadbentTapp2007,Huang2022experimental,Fang2026assisted}.

A related privacy problem arises when users rely on intermediate nodes to establish a connection. If a routing request identifies the intended recipient, the intermediate node learns whom the sender wishes to contact before the connection is established. We consider a network in which a sender, Alice, and several clients are connected to the same untrusted node, Bob, who distributes entanglement and performs the routing. Alice shares no trusted direct entanglement with the clients. Can Alice establish Bell pairs with a chosen client while making attempts by Bob to learn that choice detectable?

A closely related problem arises in private information retrieval (PIR), where a user wants to retrieve a database entry without revealing its index to the database~\cite{Chor1998}. Quantum private queries (QPQ) provide a cheat-sensitive approach to this task~\cite{Giovannetti2008,Giovannetti2010}. The user sends a plain query and a superposed query combining the requested address with a reference whose answer is known. Their order is secret, and the first reply is returned before the second query is sent. Reading the address leaves the plain query unchanged, but can leave a record of the two branches of the superposed query and thereby reduce its coherence. Testing the returned superposition can reveal this disturbance. Closer to the routing setting, private queries have also been combined with secret sharing to hide the recipient of a message from several noncooperating quantum data centers~\cite{Liu2023}.

In this paper, we adapt QPQ to quantum communication through a single untrusted node. The client address plays the role of the database index, while the reference query selects no client. Bob answers a query either as a router, which coherently selects a client link~\cite{Pirker2026}, or as a repeater, which joins two links through coherent entanglement swapping~\cite{Zukowski1993,MiguelRamiroPirkerDur2021}. Unlike a database answer, the reply is not held by Alice alone: on the addressed branch of the superposed query, Alice and the selected client share Bell pairs, so the superposed reply spans both endpoints. The two-query protocol of Ref.~\cite{oliviero2026cheat} tests coherence on Alice's registers after a favorable Bell-measurement outcome at the client, leaving the pairs from the plain reply unverified. Teleportation would remove this restriction: if those pairs were ideal, teleporting the client's share through them would allow Alice to test the full reply for every Bell outcome~\cite{Bennett1993}.

To overcome these limitations, we introduce a third query. Alice sends two plain queries and one superposed query in a secret order, but waits until all three replies arrive before choosing which plain reply to test. This reply can be tested directly or used to teleport the client's share of the superposed reply, leaving the other available as the output if verification succeeds.

The resulting rejection probability constrains both the quality of the retained Bell pairs and the information Bob can obtain about the destination. We prove a linear bound on the probability of accepting pairs that fail an ideal Bell test and an $O(\varepsilon^{1/4})$ acceptance-weighted trace-distance bound for destination privacy, where $\varepsilon$ is the overall rejection probability. Both estimates allow coherent attacks across the three calls and have constants independent of the number of clients and Bell pairs.

\section{Network model}\label{sec:main-model}

Alice's task is to establish $L\ge1$ Bell pairs with a chosen client $j$ among $N\ge2$ clients, while keeping the choice private from the node connecting them. We consider a single untrusted node, Bob, who has a quantum connection to Alice and to each client. Bob supplies the states used to establish entanglement and acts as either a router or a repeater. Since Alice shares no trusted direct entanglement with any client, all entanglement between them must be established through Bob. Alice and the clients, however, have trusted, ideal local devices and quantum memories. They apply the public routing corrections locally, while Alice and the selected client perform the verification tests~\cite{Pappa2012,ZhuHayashi2019}.

The protocol proceeds in successive calls, each initiated by a query from Alice and involving a separate set of registers. We describe a single call, omitting its index, while the complete implementations are given in Appendix~\ref{app:routing-models}. Alice prepares an address register $A$, which is the only register sent to Bob. At the end of the call, Alice holds an $L$-qubit data register $R$, while each client $k$ holds an $L$-qubit register $C^{(k)}$. In the honest implementation, each client's register initially contains the client-side halves of $L$ Bell pairs shared with Bob.

The router and repeater differ in how they establish entanglement between Alice and the selected client (Fig.~\ref{fig:routing}). In the router, Bob prepares $R$ locally and coherently swaps it with the locally held halves of the selected client's Bell pairs. In the repeater, Alice initially holds $R$ as the Alice-side share of $L$ Bell pairs with Bob, who then connects the Alice--Bob and Bob--client pairs through coherent entanglement swapping. In both cases, the target is the ideal state of $L$ Bell pairs, $\ket{\Phi_d^+}=\ket{\Phi^+}^{\otimes L}$, where $d=2^L$ and $\ket{\Phi^+}=(\ket{00}+\ket{11})/\sqrt2$.

\definecolor{routingCream}{HTML}{FDBF68}
\definecolor{routingOrange}{HTML}{F99D1B}
\definecolor{routingGreen}{HTML}{00978D}
\definecolor{routingBlue}{HTML}{006EB8}
\definecolor{routingGray}{HTML}{858D96}
\tikzset{
  endpoint/.style={draw=routingGreen!95!black, fill=routingGreen!7,
    rounded corners=2pt, line width=0.9pt},
  nodeparty/.style={draw=routingOrange!95!black, fill=routingCream!17,
    rounded corners=2pt, line width=0.9pt},
  passiveclient/.style={draw=routingGray, fill=routingGray!8,
    rounded corners=2pt, line width=0.7pt},
  link/.style={thick, routingGreen!85!black, decorate,
    decoration={snake, amplitude=1.0pt, segment length=4pt}},
  msg/.style={-{Latex[length=1.5mm]}, semithick, draw=routingBlue!90!black},
  querymsg/.style={msg, draw=routingOrange!95!black},
}

\newcommand{\routingpanel}[1]{%
  \begin{tikzpicture}[x=1cm,y=1cm,font=\footnotesize]
    \draw[endpoint] (0,-1.45) rectangle (1.50,1.45);
    \node at (0.75,1.69) {Alice};
    \draw[nodeparty] (2.65,-1.45) rectangle (4.75,1.45);
    \node at (3.70,1.69) {Bob};

    \draw[endpoint] (6.10,0.82) rectangle (7.88,1.52);
    \node[font=\scriptsize] at (6.99,1.33) {client $j$};
    \node[font=\scriptsize] at (6.99,1.01) {$C^{(j)}$};
    \draw[passiveclient] (6.10,0.05) rectangle (7.88,0.75);
    \node[font=\scriptsize] at (6.99,0.56) {client $k$};
    \node[font=\scriptsize] at (6.99,0.24) {$C^{(k)}$};
    \node at (6.99,-0.37) {$\vdots$};
    \draw[passiveclient] (6.10,-1.49) rectangle (7.88,-0.79);
    \node[font=\scriptsize] at (6.99,-0.98) {client $N$};
    \node[font=\scriptsize] at (6.99,-1.30) {$C^{(N)}$};

    \draw[link] (4.75,1.17) -- (6.10,1.17);
    \draw[link] (4.75,0.40) -- (6.10,0.40);
    \draw[link] (4.75,-1.14) -- (6.10,-1.14);
    \node at (0.75,0.83) {$A$};
    \node at (0.75,-0.87) {$R$};
    \draw[querymsg] (1.50,0.52) -- node[above] {$A$} (2.65,0.52);
    \ifx r#1
      \node[align=center,font=\footnotesize] at (3.70,0.00) {Quantum\\router};
      \draw[msg] (2.65,-0.30) -- node[below] {$A,R$} (1.50,-0.30);
    \else
      \node[align=center,font=\footnotesize] at (3.70,0.00) {Quantum\\repeater};
      \draw[msg] (2.65,-0.30) -- node[below] {$A$} (1.50,-0.30);
      \draw[link] (1.50,-1.14) -- (2.65,-1.14);
    \fi
    \node[font=\scriptsize] at (3.70,-0.85) {broadcasts $\lambda$};
  \end{tikzpicture}%
}

\begin{figure*}[t]
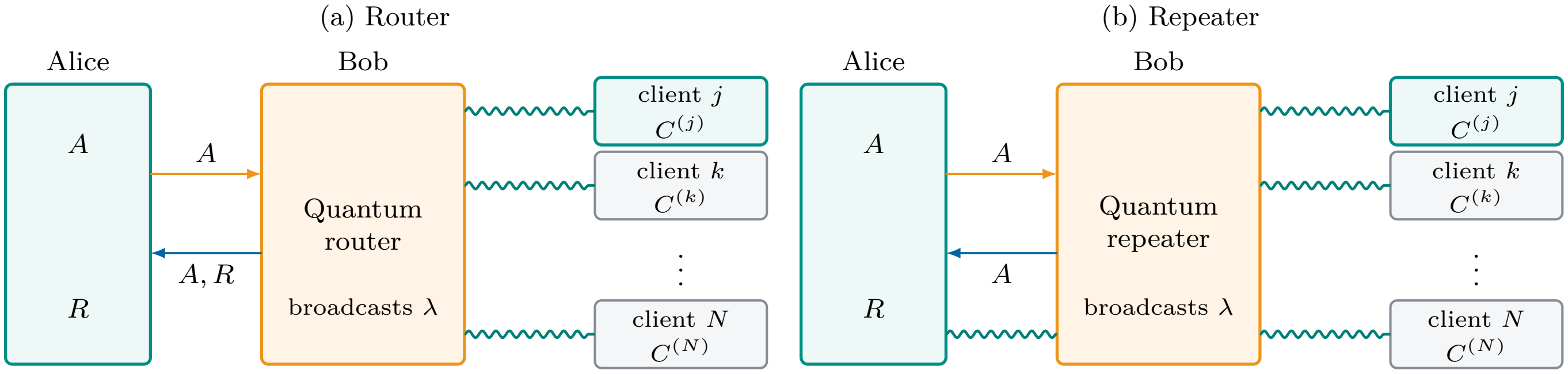

  \centering
  \begin{minipage}[t]{0.49\textwidth}
    \centering
    (a) Router\\[2pt]
    \resizebox{\linewidth}{!}{\routingpanel{r}}
  \end{minipage}%
  \hfill
  \begin{minipage}[t]{0.49\textwidth}
    \centering
    (b) Repeater\\[2pt]
    \resizebox{\linewidth}{!}{\routingpanel{p}}
  \end{minipage}
  \caption{Honest routing of one call. Green wavy lines denote
  initially shared Bell pairs. (a) The router prepares $R$ and
  returns $A,R$ to Alice. (b) The repeater uses Bell pairs shared
  with Alice, who keeps $R$, and returns only $A$.
  Both devices act coherently on the address and broadcast
  a routing record $\lambda$. After correction, address $j$
  yields $L$ Bell pairs on $RC^{(j)}$, whereas address $0$
  selects no client. Client $j$ is highlighted for illustration,
  not because Bob knows Alice's choice.}
  \label{fig:routing}
\end{figure*}

The address register $A$ carries Alice's query. The plain query $\ket j$ selects client $j$, while the reference query $\ket0$ selects no client. The superposed query $\ket{j_+}=(\ket0+\ket j)/\sqrt2$ is a superposition of these two addresses. In each call, a single address register controls the routing of all $L$ pairs. Bob returns $A$ in both implementations, while the router also returns $R$. In addition, Bob broadcasts a classical routing record $\lambda$ to Alice and all clients, specifying the corrections needed to obtain the target output states. With honest routing, the distribution of $\lambda$ is independent of the address, so the record reveals no information about Alice's query.

A dishonest Bob may depart arbitrarily from these operations, and we place no restriction on Bob's computational power. Bob may prepare the link systems jointly and use quantum memory to act coherently across the calls. Bob's initial state and strategy must be independent of the destination $j$ and Alice's other private choices. However, Bob may adapt the operations to previous interactions and any available public information~\cite{GutoskiWatrous2007,Chiribella2009}. In particular, Bob may return arbitrary states and announce any well-formed routing record. We assume that each execution is finite dimensional, but impose no uniform bound on the dimension of Bob's memory across different strategies.

Each call must return the required registers and a common routing record by a fixed deadline before Alice sends the next query. The returned registers are then outside Bob's control, and any missing, late, or invalid reply causes rejection and terminates the protocol.

Verification uses a secure classical channel between Alice and the selected client, Charlie, whose use is hidden from Bob. Following successful routing, Alice publicly announces the verification choices and the final decision at fixed times. Appendix~\ref{app:physical-verification} describes the procedure.

\section{Three-query routing and verification}\label{sec:main-protocol}

We now describe how Alice can verify the entanglement supplied by Bob while retaining Bell pairs for communication with the selected client. The protocol uses three queries: two plain queries $\ket j$ and one superposed query $\ket{j_+}$. The superposed query allows Alice to test whether Bob has preserved coherence, while the two plain queries provide separate replies, one for verification and the other for the final output. Following QPQ, Alice chooses the position $t$ of the superposed query uniformly at random and keeps it secret during routing. Each query is sent only after the previous call has succeeded, and Alice and the clients then apply the corrections specified by Bob's public routing record. Once all three replies have been returned, Alice chooses one of the two plain replies uniformly at random for verification. Since the replies have already been fixed, Bob cannot adapt them to this choice, even when their states are correlated. We call the selected reply the \emph{helper}, while the other is retained as the candidate output.

The verification tests the replies against the states expected from honest routing and ideal initial Bell pairs. After the appropriate corrections, the router and repeater produce the same ideal states, independently of the public routing record (Appendix~\ref{app:routing-models}). For a plain query, Alice and client $j$ share $L$ Bell pairs. In both plain and superposed replies, the unselected clients' registers are in the state $\ket0^{\otimes L}$, uncorrelated with the remaining systems. For the superposed query $\ket{j_+}$, the joint state of Alice and client $j$ is
\begin{equation}
\ket{\Psi_j}
= \frac{\ket j_A\ket{\Phi_d^+}_{RC^{(j)}}
+\ket0_A\ket0_R^{\otimes L}
\ket0_{C^{(j)}}^{\otimes L}}{\sqrt2}.
\label{eq:main-superposed-reply}
\end{equation}
Alice cannot measure the complete superposed reply locally, since Charlie holds part of it. Teleportation through an ideal helper transfers Charlie's share to Alice, allowing a test of the full state, including coherence between its two branches.

The helper thus has two possible roles: it can be tested directly, or
used for this teleportation. Alice chooses between them independently of the helper, performing the direct test with
probability $2/3$ and the teleportation test with probability $1/3$.
Alice also samples a Pauli string $P$ uniformly from
$\mathcal P_L=\{I,X,Y,Z\}^{\otimes L}$, independently of the test choice. The string is used only in the direct test but is announced in either case, together with the superposed-query position $t$, the helper's position, and the chosen test. Alice then contacts Charlie through the secure classical channel.

In the direct test, Alice and client $j$ each measure $P$ on their share
of the helper, which each party can do by measuring the corresponding
single-qubit Pauli operators and multiplying the
outcomes~\cite{PallisterLindenMontanaro2018}. Write $a,c\in\{\pm1\}$ for
Alice's and the client's results. The client sends $c$ to Alice
privately, and the test passes if $ac=(-1)^{\#Y(P)}$, where $\#Y(P)$
counts the $Y$ factors in $P$.

In the teleportation test, Charlie performs Bell measurements on corresponding qubits of the superposed reply and the helper and sends the outcomes privately to Alice. Alice then uses these outcomes to correct the helper register~\cite{Bennett1993} before projecting it, together with the superposed address and data register, onto $\ket{\Psi_j}$ of Eq.~\eqref{eq:main-superposed-reply}. With an ideal helper, teleportation transfers Charlie's share of the reply to Alice and preserves its coherence with the address. The two tests complement each other: a phase flip in the helper can cancel a matching phase flip in the superposed reply during teleportation~\cite{BowenBose2001}, and the direct test can detect this error in the helper. Both tests use only local operations and classical communication.

In addition to the chosen test, Alice checks that both plain address registers are in the state $\ket j$. Acceptance requires all these checks to pass. On acceptance, Alice and Charlie discard the helper and the superposed reply, retaining the data registers of the other plain reply without measuring them. The remaining clients do not participate in verification or send any reports. Appendix~\ref{app:physical-verification} describes the complete protocol and derives the measurement operators for acceptance.

Honest runs always pass this verification. With honest links and
routing, the corrections give the target states for every routing
record, including ideal Bell pairs in the helper, so the direct test
passes for every Pauli string. In the teleportation test, each Bell
outcome gives the target state after correction, so this test passes as
well. The protocol therefore accepts with certainty and leaves Alice and
the client with $L$ Bell pairs for every query order and choice of
helper, whereas the two-query protocol of Ref.~\cite{oliviero2026cheat}
conditioned its test on a particular Bell outcome.

Both the router and the repeater must preserve the coherence between the addressed and reference branches of Alice's query. In the router, this requires coherent access to Bob's halves of the Bell pairs shared with the clients, similar to coherent addressing in quantum random access memory and quantum data centers~\cite{GiovannettiLloydMaccone2008QRAM,Liu2023}. In the repeater, Bob must instead select the inputs to the Bell measurement coherently, without revealing the address.

The two implementations also differ in their resources. The router uses
$3NL$ distributed Bell pairs, $L$ per client per call, and prepares one
local $L$-qubit data register per call, whereas the repeater uses
$3(N+1)L$ distributed Bell pairs because it also needs $L$ pairs between
Alice and Bob for each call. In both implementations, Alice sends an
address of $n_A=\lceil\log_2(N+1)\rceil$ qubits to Bob, who returns it,
and the router also sends the data register to Alice. After the Bell
pairs have been distributed, the three calls thus transmit $6n_A+3L$
qubits with the router and $6n_A$ with the repeater.

On the classical side, with honest routing, Bob broadcasts a total of
$3(N+1)L$ bits for the router and $3(N+3)L$ bits for the repeater, whose
messages also include the Bell outcomes. Alice notifies only Charlie
through their secure classical channel, and Charlie returns one Pauli
outcome bit for the direct test or $2L$ Bell-outcome bits for the
teleportation test. No reports are requested from other clients. Alice
announces the Pauli string using $2L$ bits, while the query order,
helper, and test choices together take a constant number of bits.
These counts exclude any overhead associated with the secure channel
and the public broadcast.

\section{Destination privacy and output certification}
\label{sec:main-results}

The protocol allows Alice to test the states supplied by Bob while retaining one plain reply without measuring it. However, passing verification does not necessarily mean that the retained Bell pairs are ideal or that Bob has obtained no information about the destination. We now show how the rejection probability bounds both the quality of the retained entanglement and the information available to Bob.

We first consider the quality of the output. Since the retained Bell pairs are not measured during verification, we introduce a hypothetical test to determine whether they are in the ideal state. Let $O$ denote the retained registers, and consider the two-outcome measurement $\{\Pi_O,I_O-\Pi_O\}$, where $\Pi_O=\ketbra{\Phi_d^+}{\Phi_d^+}$ projects onto the ideal Bell pairs. We denote the failure outcome $I_O-\Pi_O$ by $\mathrm{fail}_O$. This measurement is not performed in the protocol; it serves only to define the output error that we wish to bound.

For the second guarantee, let $J$ denote the uniformly chosen destination
and write $\varepsilon=\Pr(\mathrm{reject})$, including unsuccessful
calls and failed verification. Bob's information is collected in the
register $B$, which contains Bob's final quantum memory and the classical
information available to Bob, including the routing records and the
observable verification messages. For each destination $j$, let $\widetilde\rho_B^{(j)}$ denote Bob's subnormalized state on accepted runs, with $\Tr\widetilde\rho_B^{(j)}=\Pr(\mathrm{accept}\mid J=j)$. We compare these states with their average $\widetilde\rho_B=N^{-1}\sum_j\widetilde\rho_B^{(j)}$, whose trace is $1-\varepsilon$~\cite{PortmannRenner2022}.

We measure this closeness in trace distance. For positive operators
$X,Y$, write $D(X,Y)=\tfrac12\|X-Y\|_1$, where $\|\cdot\|_1$ is the
trace norm.

Let $\chi_{\mathrm{acc}}$ denote the Holevo information of Bob's
normalized accepted states (in bits), weighted by the probabilities
$\Pr(J=j\mid\mathrm{accept})$ (and set to zero if acceptance never
occurs).

\begin{theorem}\label{thm:main-result}
Consider either three-query protocol of Sec.~\ref{sec:main-protocol}
under the assumptions of Sec.~\ref{sec:main-model}, with a uniform
destination. For every coherent strategy of Bob across the three
calls, the output bound
\begin{equation}
 \Pr(\mathrm{accept}\wedge\mathrm{fail}_O\mid J=j)
 \le 3\Pr(\mathrm{reject}\mid J=j)
 \label{eq:main-security-bounds}
\end{equation}
holds for each $j$. The accepted states satisfy
\begin{equation}
 \frac1N\sum_{j=1}^N D\left(\widetilde\rho_B^{(j)},\widetilde\rho_B\right)
 \le 270\varepsilon^{1/4}.
 \label{eq:main-accepted-distance}
\end{equation}
The corresponding acceptance-weighted Holevo information obeys
\begin{equation}
 \Pr(\mathrm{accept})\,\chi_{\mathrm{acc}}
 \le 540\varepsilon^{1/4}\log_2 N.
 \label{eq:main-holevo-bound}
\end{equation}
With honest links and operations, the protocol accepts with
certainty and retains $L$ Bell pairs.
\end{theorem}

The proof is given in Appendix~\ref{app:destination-privacy} (Theorem~\ref{thm:quantitative-routing}) and applies to both the router and the repeater, since they produce the same ideal replies after correction. The output guarantee can also be expressed directly in terms of the retained state. For any destination with nonzero acceptance probability, Eq.~\eqref{eq:physical-output-decoupling} bounds the trace distance between the joint state conditioned on acceptance and a product of ideal Bell pairs with the actual marginal state of Bob and all other remaining systems.

The output guarantee relies on the two verification tests and the random choice of the helper. The direct test checks the helper's Bell correlations, while the teleportation test uses that helper to test the superposed reply. Together they bound deviations from the ideal tested state. Because the helper is chosen only after Bob has returned both plain replies, this bound also constrains the quality of the other reply, even when the two are correlated. A small rejection probability therefore limits the chance of accepting incorrect Bell pairs, as shown in Appendix~\ref{app:physical-verification}.

The privacy guarantee follows from the same verification bound, but requires an additional step. The sequential information--disturbance argument of QPQ relates the information obtained by Bob to how well the address registers are preserved. Our verification procedure, however, tests joint states involving both the addresses and the data registers held by Alice and Charlie. We must therefore show how the verification bound can be used to control the address registers alone.

To establish this connection, we introduce a virtual change of basis. For each client $k$, we choose a unitary on $RC^{(k)}$ that maps the ideal Bell-pair state to the all-zero state. Applying these unitaries coherently, controlled by the address register, defines a single transformation that is independent of Alice's chosen destination. On the target subspace tested by the protocol, this transformation recovers the original query states in the address registers, regardless of the states held by the unselected clients.

This change of basis can be introduced between successive calls without affecting Bob's operations, since the endpoint registers are outside Bob's control once they have been returned. Consequently, the verification bound also guarantees that the address registers pass their ideal-state projections with high probability. More precisely, for any fixed destination and query order, the weight outside the tested target subspace is at most six times the rejection probability. Since the rejection probability for any individual order is at most three times its average over the three orders, each address-prefix projection fails with probability at most $18\Pr(\mathrm{reject}\mid J=j)$.

These passing probabilities allow us to apply the information--disturbance argument of QPQ. The central observation is that two nonorthogonal queries cannot be returned unchanged while leaving different information in Bob's memory. Indeed, preservation of inner products forces the final memory states to coincide whenever the queries are returned perfectly from the same initial memory. Theorem~\ref{thm:approximate-sequential-rigidity} extends this argument to sequential queries that are preserved only approximately. In particular, for an error $\delta=18\Pr(\mathrm{reject}\mid J=j)<1$, the normalized state of the remaining systems after projection onto the ideal addresses differs by at most $64\delta^{1/4}$ in trace distance from the state obtained by sending three reference queries. Since this reference state is independent of the destination, the bound limits the information Bob can retain about Alice's choice.

It remains to relate the address-projection estimate to Bob's actual view on accepted runs. Since the tested target subspace is contained in the ideal-address subspace, the difference between the two projections is controlled by the rejection probability. On the target subspace, verification always accepts, and Bob's public view can be generated independently of the destination, since the public choices reveal no information about Alice's choice and Alice's communication with Charlie is secure. Gentle measurement then controls the error introduced by the projection, and averaging over query orders and destinations yields Eq.~\eqref{eq:main-accepted-distance}.

\paragraph{Conditioning on acceptance.}
Since both bounds are weighted by the acceptance probability, they can be converted into guarantees conditioned on acceptance. For any destination with nonzero acceptance probability, dividing Eq.~\eqref{eq:main-security-bounds} by $\Pr(\mathrm{accept}\mid J=j)$ bounds the probability that the retained pairs fail the hypothetical Bell test. Similarly, for $\varepsilon<1$, dividing the privacy bound in Eq.~\eqref{eq:main-accepted-distance} by $1-\varepsilon$ gives the comparison conditioned on acceptance. This bound accounts both for the information Bob obtains and for any bias in the accepted destinations, whose distribution is
\begin{equation}
\Pr(J=j\mid\mathrm{accept})
=\frac{\Pr(\mathrm{accept}\mid J=j)}{N(1-\varepsilon)}.
\end{equation}
In particular, Bob's optimal guessing probability on accepted runs is at most $1/N$ plus the conditional trace distance~\cite{PortmannRenner2022}.

The privacy guarantee does not imply that Bob learns nothing whenever Alice accepts. Indeed, Bob can learn the destination with certainty while the protocol still accepts with high probability. Consider an adaptive address-measurement attack: Bob measures the first address in the computational basis. If the outcome is nonzero, it equals $j$, and Bob routes the remaining queries honestly without measuring their addresses. If the outcome is $0$, the first query must have been superposed, so Bob measures the second, necessarily plain, address to learn $j$; Bob then routes the remaining queries honestly. In either case the destination is known with certainty. Only when the superposed query is first (probability $1/3$) is its coherence disturbed. Then the corrected reply is an incoherent mixture of its two orthogonal branches, and the teleportation test, selected with probability $1/3$, rejects with probability $1/2$. All other checks pass. Thus the overall rejection probability is $1/18$, independently of $L$.

\section{Conclusion}

We asked whether Alice can establish Bell pairs with a chosen client
through an untrusted router or repeater while making attempts to
learn that choice detectable. In database retrieval, QPQ uses a
superposed query to test for such attempts. In routing, however, the
superposed reply spans both endpoints, and testing it with entanglement
supplied by the same node can allow errors to cancel. A second plain
query addresses this difficulty. After Bob has fixed all three replies,
Alice randomly chooses one plain reply, which Alice and the selected
client either test directly or use to teleport the client's share of
the superposed reply. The other plain reply is retained as output upon
acceptance. Direct verification can reveal errors that would otherwise
cancel during teleportation.

This verification yields two guarantees. For each destination, the
probability of accepting and failing a hypothetical projection onto the
ideal Bell-pair state is bounded linearly by the rejection probability.
For a uniform destination, the average trace distance between Bob's
subnormalized accepted states and their mean is $O(\varepsilon^{1/4})$,
where $\varepsilon$ is the overall rejection probability. The bounds hold against arbitrary coherent attacks
across the three calls, with constants independent of the number of
clients and Bell pairs.

A natural extension is to consider quantum networks with multiple untrusted routers or repeaters~\cite{Kristjansson2024}. In such networks, several intermediate nodes may participate in establishing entanglement, potentially combining their quantum information and routing records to learn the destination. An interesting question is whether the verification procedure can be extended to this setting, while maintaining guarantees on both the distributed entanglement and the information obtained by the intermediate nodes.

\section*{Acknowledgments}
The authors thank Seth Lloyd and Armando Bellante for useful discussions. S.F.E.O.'s work has been supported by the BMFTR (DAQC, MuniQC-Atoms, QuSol, Hybrid++, PasQuops, PraktiQOM), Clusters of Excellence (ML4Q, MATH+), the QuantERA (SDPCode), the Munich Quantum Valley, Berlin Quantum, the Quantum Flagship (Millenion, Pasquans2), the DFG (CRC 183, SPP 2514), the European Research Council (DebuQC), and the Alexander-von-Humboldt Foundation. 

\emph{Large Language models were only used to edit the manuscript. All results were derived by hand by the authors}

\bibliographystyle{apsrev4-2}
\bibliography{bib3}

\onecolumngrid
\appendix
 \section{Preliminary results}\label{app:impossibility}

In this section, we establish two results used in the proof of destination privacy, independently of the routing implementation. The first extends the information--disturbance argument of QPQ to sequential queries. The second shows how verification bounds both the deviation from the ideal tested subspace and the quality of the retained reply. In Appendix~\ref{app:destination-privacy}, these results are combined after a change of basis on the endpoint registers.

\subsection{Notation and conventions}

We write $\|X\|_1=\Tr\sqrt{X^\dagger X}$ for the trace norm of a trace-class operator $X$, and $\|\ket{\psi}\|=\sqrt{\braket{\psi}{\psi}}$ for the Hilbert-space norm of a vector $\ket{\psi}$. For positive operators $X$ and $Y$, we use the trace distance~\cite{Wilde2017}
\begin{equation}
 D(X,Y)=\tfrac12\|X-Y\|_1 .
\end{equation}
For Hermitian operators, $X\ge Y$ means that $X-Y$ is positive semidefinite. An accepting branch is represented by a completely positive, trace-nonincreasing map $\mathcal E$ with effect $E=\mathcal E^*(I)$. On a normalized input $\rho$, the trace of $\mathcal E(\rho)$ is $\Tr(E\rho)$, the acceptance probability. We use the same trace-distance formula for subnormalized outputs so that comparisons between accepting branches retain their acceptance weights.

\subsection{Information and disturbance in sequential queries}

The question is how much information Bob can retain about the destination when each query register must be returned before the next one arrives. We formalize the information--disturbance argument of quantum private queries~\cite{Giovannetti2008,Giovannetti2010} for this setting, first for queries that are returned exactly and then for the non-exact setting involving three queries. For a fixed destination $j$, the plain query is $\ket j$, while the superposed query is $\ket{j_+}=(\ket0+\ket j)/\sqrt2$, where $\ket0$ denotes the reference query. Alice's queries form a tested list, that is, a list of length $s$ containing one superposed query and $s-1$ plain queries. We denote the set of such lists by $\mathcal Z_s(j)$ and write $\ket z$ for the corresponding product input. In an $m$-round process, $z_t\in\mathcal Z_m(j)$ denotes the list whose superposed query occupies position $t$.

We describe Bob's strategy by a sequence of isometries. Bob begins with a fixed unit vector $\ket\omega\in B_0$, independent of the destination and query order. Including a purification of Bob's initial state and the environments of Bob's operations in the memory registers gives an isometric description~\cite{Wilde2017,GutoskiWatrous2007}. In round $s$, Bob applies $U_s:A_s\otimes B_{s-1}\to A_s\otimes B_s$ and returns $A_s$. Each $U_s$ acts trivially on the other query registers. We write $V_s=U_s\cdots U_1$, with identities on the registers not acted on in each round.

If every tested list is returned exactly, the overlap forces Bob to keep the same memory for the two inputs at each round. The return order lets this constraint propagate through the entire process.

\begin{theorem}\label{thm:exact-sequential-rigidity}
Let $m\ge 2$ and fix a destination $j\neq 0$. Suppose that, for every $t\in\{1,\ldots,m\}$, the reduced state of the returned query registers after the interaction $V_m$ on input $\ket{z_t}\ket\omega$ is $\ketbra{z_t}{z_t}$. Then there exists a unit vector $\ket{\phi_m}\in B_m$ such that
\begin{equation}
V_m(\ket\varphi\ket\omega)
=\ket\varphi\ket{\phi_m}
\qquad
\text{for all }\ket\varphi\in
\operatorname{span}\{\ket0,\ket j\}^{\otimes m}.
\label{eq:exact-sequential-action}
\end{equation}
Furthermore, if the hypothesis holds for multiple destinations with the same initial memory state and sequential isometries, the vector $\ket{\phi_m}$ is independent of the destination.
\end{theorem}

\begin{proof}
Let $\mathcal H_j=\operatorname{span}\{\ket0,\ket j\}$, and recall that $\ket{j_+}=(\ket0+\ket j)/\sqrt2$ denotes the superposed query, with $\braket j{j_+}=1/\sqrt2$. We prove by induction that, after each round $s\in\{0,\ldots,m\}$, there exists a unit vector $\ket{\phi_s}\in B_s$ such that
\begin{equation}
V_s(\ket\varphi\ket\omega)
=\ket\varphi\ket{\phi_s}
\qquad
\text{for every }\ket\varphi\in\mathcal H_j^{\otimes s}.
\end{equation}
In other words, the first $s$ queries are returned unchanged, while Bob's memory is independent of their input state. For $s=0$, the assertion holds with $\ket{\phi_0}=\ket\omega$.

Suppose the assertion holds after round $s-1$. We consider two tested lists whose queries in position $s$ are different. The list $z_s$ contains $\ket{j_+}$ in position $s$, whereas any list $z_t$ with $t\ne s$ contains $\ket j$ in that position. Such a second list always exists because $m\ge 2$.

In both cases, the first $s-1$ queries belong to $\mathcal H_j^{\otimes(s-1)}$. By the induction hypothesis, these registers are returned unchanged and Bob's memory immediately before round $s$ is $\ket{\phi_{s-1}}$, independently of the chosen list. Consequently, the two possible inputs to the isometry $U_s$ are $\ket j\ket{\phi_{s-1}}$ and $\ket{j_+}\ket{\phi_{s-1}}$.

By hypothesis, the final state of the returned registers is exactly the corresponding tested state. In particular, the reduced state of $A_s$ is $\ketbra j j$ or $\ketbra{j_+}{j_+}$, according to the query in position $s$. Since all subsequent isometries act trivially on $A_s$, they cannot change its reduced state. The register $A_s$ must therefore already have this pure state immediately after round $s$.

A pure reduced state implies that the register is uncorrelated with the remaining system. Hence there exist unit vectors $\ket{\phi_j^{(s)}}$ and $\ket{\phi_{j_+}^{(s)}}$ in $B_s$ such that
\begin{align}
U_s(\ket j\ket{\phi_{s-1}})
&=\ket j\ket{\phi_j^{(s)}},\\
U_s(\ket{j_+}\ket{\phi_{s-1}})
&=\ket{j_+}\ket{\phi_{j_+}^{(s)}}.
\end{align}

We now use the fact that $U_s$ preserves inner products. Taking the inner product of these two identities gives
\begin{equation}
\braket j{j_+}
=
\braket j{j_+}
\braket{\phi_j^{(s)}}{\phi_{j_+}^{(s)}}.
\end{equation}
Since $\braket j{j_+}=1/\sqrt2$ is nonzero, we obtain $\braket{\phi_j^{(s)}}{\phi_{j_+}^{(s)}}=1$. The two vectors therefore coincide. Denoting their common value by $\ket{\phi_s}$, we conclude that $U_s$ returns both $\ket j$ and $\ket{j_+}$ unchanged while producing the same memory state.

These two query states span $\mathcal H_j$, since $\ket0=\sqrt2\ket{j_+}-\ket j$. By linearity,
\begin{equation}
U_s(\ket\psi\ket{\phi_{s-1}})
=\ket\psi\ket{\phi_s}
\qquad
\text{for every }\ket\psi\in\mathcal H_j.
\end{equation}
Combining this identity with the induction hypothesis establishes the assertion for all states in $\mathcal H_j^{\otimes s}$, including superpositions and entangled states across the query registers. This completes the induction and proves \eqref{eq:exact-sequential-action}.

It remains to establish independence from the destination. Suppose the hypothesis holds for several destinations with the same initial memory state and sequential isometries. For each destination $j$, the first part of the proof gives a unit vector $\ket{\phi_m^{(j)}}$ satisfying
\begin{equation}
V_m(\ket0^{\otimes m}\ket\omega)
=\ket0^{\otimes m}\ket{\phi_m^{(j)}},
\end{equation}
because $\ket0^{\otimes m}\in\mathcal H_j^{\otimes m}$ for every $j$. The input and the isometry on the left-hand side are independent of the destination. Therefore, all vectors $\ket{\phi_m^{(j)}}$ coincide, proving the final assertion.
\end{proof}

The preceding theorem requires the tested queries to be returned exactly, whereas verification only shows that they pass their ideal-state projections with high probability. We therefore show that, in this case, the state held by Bob after these projections is close to a reference state independent of the destination. We follow the projection-based approach used in the two-query
fidelity argument of Ref.~\cite{Giovannetti2010}.
For a query list $z$ of length $s$, let
$\ket{\Psi_z}=V_s(\ket z\ket\omega)$ denote the joint state
of the returned registers and Bob's memory. We project the
returned registers onto the ideal state $\ket z$ and denote
the probability of this outcome by $p_z$. Conditional on
this outcome, Bob's memory is described by the normalized
vector $\ket{\phi_z}$, defined by
\begin{equation}
 p_z=\|(\bra z\otimes I)\ket{\Psi_z}\|^2,\qquad
 \ket{\phi_z}
 =\frac{(\bra z\otimes I)\ket{\Psi_z}}{\sqrt{p_z}},
 \quad p_z>0.
 \label{eq:sequential-projections}
\end{equation}

The conditional memory states must be compared across different
destinations, so we need a common reference. We obtain it by sending
only the reference query $\ket0$: for a sequence of $s$ such queries,
we define
\begin{equation}
 \sigma_s
 =\Tr_{A_1\cdots A_s}
 \ketbra{\Psi_{0^s}}{\Psi_{0^s}}.
 \label{eq:sequential-reference}
\end{equation}
Unlike $\ket{\phi_z}$, this state is obtained without conditioning on a
measurement outcome, and since the initial memory and the sequential
isometries are fixed, $\sigma_s$ is independent of the destination. The
following theorem bounds the trace distance between this reference
state and the conditional memory states associated with the tested
lists.

\begin{theorem}\label{thm:approximate-sequential-rigidity}
Fix a destination $j\neq0$ and let $0\le\varepsilon<1$.
Suppose that the one-round passing probabilities satisfy
$p_j,p_{j_+}\ge1-\varepsilon$ and that
\begin{equation}
p_z\ge(1-\varepsilon)^2
\qquad\text{for all }z\in\mathcal Z_2(j).
\end{equation}
Then
\begin{equation}
D(\ketbra{\phi_z}{\phi_z},\sigma_2)
\le32\varepsilon^{1/4}
\qquad\text{for all }z\in\mathcal Z_2(j).
\label{eq:two-query-distance}
\end{equation}
If the interaction includes a third round and
\begin{equation}
p_z\ge(1-\varepsilon)^3
\qquad\text{for all }z\in\mathcal Z_3(j),
\end{equation}
then
\begin{equation}
D(\ketbra{\phi_z}{\phi_z},\sigma_3)
\le64\varepsilon^{1/4}
\qquad\text{for all }z\in\mathcal Z_3(j).
\label{eq:three-query-distance}
\end{equation}
\end{theorem}

\begin{proof}
We begin by relating the passing probabilities to the
distance between the joint outputs and their normalized
projections. For every tested list $z$, the definition of
$\ket{\phi_z}$ gives
\begin{equation}
\|\ket{\Psi_z}-\ket z\ket{\phi_z}\|^2
=2(1-\sqrt{p_z}).
\end{equation}
By hypothesis, the passing probabilities are at least
$1-\varepsilon$ for the one-round inputs and
$(1-\varepsilon)^2$ for the two-round inputs.
Consequently,
\begin{equation}
\|\ket{\Psi_z}-\ket z\ket{\phi_z}\|
\le\sqrt{2\varepsilon}
\end{equation}
for all these inputs. For the three-round lists, the
bound $p_z\ge(1-\varepsilon)^3$ instead gives
\begin{equation}
\|\ket{\Psi_z}-\ket z\ket{\phi_z}\|
\le\sqrt{3\varepsilon},
\end{equation}
where we used
$(1-\varepsilon)^{3/2}\ge1-3\varepsilon/2$.

We next show that the conditional memory vectors
associated with different tested lists must be close.
Since $V_s$ is an isometry, it preserves the inner
products between input states:
\begin{equation}
\braket{\Psi_z}{\Psi_{z'}}=\braket z{z'}.
\end{equation}
Replacing each joint output by its normalized
projection changes this inner product by at most
the sum of the corresponding vector distances.
Thus,
\begin{align}
&|\braket z{z'}|
\left|1-\braket{\phi_z}{\phi_{z'}}\right|
\nonumber\\
&\qquad\le
\|\ket{\Psi_z}-\ket z\ket{\phi_z}\|
+
\|\ket{\Psi_{z'}}-\ket{z'}\ket{\phi_{z'}}\|.
\end{align}
For two unit vectors, their squared distance is
bounded by twice the absolute difference of their
inner product from one. Whenever the input overlap
is nonzero, we therefore obtain
\begin{align}
&\|\ket{\phi_z}-\ket{\phi_{z'}}\|^2
\nonumber\\
&\quad\le
\frac{2}{|\braket z{z'}|}
\Bigl(
\|\ket{\Psi_z}-\ket z\ket{\phi_z}\|
+
\|\ket{\Psi_{z'}}-\ket{z'}\ket{\phi_{z'}}\|
\Bigr).
\label{eq:sequential-overlap-error}
\end{align}

Recall that $\braket j{j_+}=1/\sqrt2$. Applying
\eqref{eq:sequential-overlap-error} to the two
one-round inputs gives
\begin{equation}
\|\ket{\phi_j}-\ket{\phi_{j_+}}\|
\le3\varepsilon^{1/4}.
\label{eq:one-round-memory-error}
\end{equation}
Two distinct tested lists of length two or three
differ only in the two positions occupied by their
superposed queries. Their overlap is therefore
$1/2$. Using the corresponding projection bounds
in \eqref{eq:sequential-overlap-error}, we obtain
\begin{equation}
\|\ket{\phi_z}-\ket{\phi_{z'}}\|
\le4\varepsilon^{1/4}
\label{eq:tested-memory-error}
\end{equation}
for any two tested lists of the same length two or
three.

We now use these estimates to control the sequential
interaction. The idea is to choose a common memory
vector after each round and show that the corresponding
isometry approximately preserves both $\ket j$ and
$\ket{j_+}$ with that memory fixed. By linearity,
this will also control its action on $\ket0$.

For the first round, choose
$\ket{b_1}=\ket{\phi_{j_+}}$. The projection bound
directly gives
\begin{equation}
\|U_1(\ket{j_+}\ket\omega)
-\ket{j_+}\ket{b_1}\|
\le2\varepsilon^{1/4}.
\end{equation}
For the plain query $\ket j$, we first approximate
the output by its normalized projection and then
replace the conditional memory by $\ket{b_1}$.
Using \eqref{eq:one-round-memory-error}, we find
\begin{equation}
\|U_1(\ket j\ket\omega)
-\ket j\ket{b_1}\|
\le5\varepsilon^{1/4}.
\end{equation}
Since $\ket0=\sqrt2\ket{j_+}-\ket j$, linearity
extends these estimates to the reference query:
\begin{align}
\|U_1(\ket0\ket\omega)-\ket0\ket{b_1}\| &\le
(2\sqrt2+5)\varepsilon^{1/4} \nonumber \\
&\le8\varepsilon^{1/4}.
\label{eq:first-round-reference-error}
\end{align}

We next consider the second round and choose
$\ket{b_2}=\ket{\phi_{(j,j_+)}}$. The two tested
orders constrain the action of $U_2$ on different
inputs. For the list $(j,j_+)$, the first-round
estimate allows us to replace the memory entering
the second round by $\ket{b_1}$ at a cost of at most
$5\varepsilon^{1/4}$. The normalized projection
of the two-round output contributes at most
$2\varepsilon^{1/4}$. Since $U_2$ does not act
on the first returned register, removing the
common factor $\ket j$ gives
\begin{equation}
\|U_2(\ket{j_+}\ket{b_1})
-\ket{j_+}\ket{b_2}\|
\le7\varepsilon^{1/4}.
\label{eq:second-round-superposed-error}
\end{equation}

For the other tested order $(j_+,j)$, the
first-round replacement costs at most
$2\varepsilon^{1/4}$, and the projection of the
two-round output contributes another
$2\varepsilon^{1/4}$. We must also replace its
conditional memory by $\ket{b_2}$, which costs
at most $4\varepsilon^{1/4}$ by
\eqref{eq:tested-memory-error}. Removing the
common first-register factor gives
\begin{equation}
\|U_2(\ket j\ket{b_1})
-\ket j\ket{b_2}\|
\le8\varepsilon^{1/4}.
\label{eq:second-round-plain-error}
\end{equation}
The two estimates involve the same input memory
$\ket{b_1}$ and the same output memory $\ket{b_2}$.
We can therefore apply the linear relation for
$\ket0$ once more, obtaining
\begin{align}
\|U_2(\ket0\ket{b_1})-\ket0\ket{b_2}\|
&\le
(7\sqrt2+8)\varepsilon^{1/4}\nonumber \\
&\le18\varepsilon^{1/4}.
\label{eq:second-round-reference-error}
\end{align}

These estimates allow us to control inputs that
are not among the tested lists. Consider first
the all-reference input $(0,0)$. By
\eqref{eq:first-round-reference-error}, its
first-round output differs from
$\ket0\ket{b_1}$ by at most
$8\varepsilon^{1/4}$. This error cannot increase
under the second isometry. Combining it with
\eqref{eq:second-round-reference-error} gives
\begin{equation}
\|\ket{\Psi_{(0,0)}}-\ket{0,0}\ket{b_2}\|
\le26\varepsilon^{1/4}.
\label{eq:two-query-vector-errors}
\end{equation}
Similarly, the first-round estimate for $\ket j$
and \eqref{eq:second-round-plain-error} imply
\begin{equation}
\|\ket{\Psi_{(j,j)}}-\ket{j,j}\ket{b_2}\|
\le13\varepsilon^{1/4}.
\label{eq:two-query-plain-error}
\end{equation}
The latter bound will also be needed for the
three-round argument.

We can now establish the two-query statement.
For normalized vectors, the trace distance between
their associated pure states is bounded by their
vector distance~\cite{Wilde2017}. Applying this inequality to
\eqref{eq:two-query-vector-errors}, followed by
contractivity under partial trace, gives
\begin{equation}
D(\ketbra{b_2}{b_2},\sigma_2)
\le26\varepsilon^{1/4}.
\end{equation}
By \eqref{eq:tested-memory-error}, every
conditional memory vector associated with a
tested two-round list differs from $\ket{b_2}$
by at most $4\varepsilon^{1/4}$. The triangle
inequality therefore yields
\begin{align}
D(\ketbra{\phi_z}{\phi_z},\sigma_2)
&\le32\varepsilon^{1/4}
\qquad z\in\mathcal Z_2(j),
\end{align}
which proves \eqref{eq:two-query-distance}.

We turn to the third round. As before, we choose
a common output memory and estimate the action
of the next isometry on $\ket j$ and $\ket{j_+}$.
Set $\ket{b_3}=\ket{\phi_{(j,j,j_+)}}$ and use
$\ket{b_2}$ as the input memory for $U_3$.

The tested list $(j,j,j_+)$ has the all-plain
prefix $(j,j)$. By \eqref{eq:two-query-plain-error},
replacing the state after its first two rounds
by $\ket{j,j}\ket{b_2}$ costs at most
$13\varepsilon^{1/4}$. The normalized projection
of the three-round output contributes at most
$2\varepsilon^{1/4}$. Since the third isometry
leaves the first two registers untouched,
we obtain
\begin{equation}
\|U_3(\ket{j_+}\ket{b_2})
-\ket{j_+}\ket{b_3}\|
\le15\varepsilon^{1/4}.
\label{eq:third-round-superposed-error}
\end{equation}

To control the action on $\ket j$, consider the
tested list $(j,j_+,j)$. Its first two queries
form a tested two-round list, whose normalized
projection already has memory $\ket{b_2}$.
Replacing this prefix by
$\ket{j,j_+}\ket{b_2}$ therefore costs at most
$2\varepsilon^{1/4}$. The three-round projection
contributes another $2\varepsilon^{1/4}$,
while replacing its conditional memory by
$\ket{b_3}$ costs at most
$4\varepsilon^{1/4}$ by
\eqref{eq:tested-memory-error}. We conclude that
\begin{equation}
\|U_3(\ket j\ket{b_2})
-\ket j\ket{b_3}\|
\le8\varepsilon^{1/4}.
\label{eq:third-round-plain-error}
\end{equation}

Both third-round estimates again have the same
input and output memory vectors. Using
$\ket0=\sqrt2\ket{j_+}-\ket j$, we obtain
\begin{align}
&\|U_3(\ket0\ket{b_2})-\ket0\ket{b_3}\|
\nonumber\\
&\qquad\le
(15\sqrt2+8)\varepsilon^{1/4}
\le30\varepsilon^{1/4}.
\label{eq:third-round-reference-error}
\end{align}
Combining this inequality with
\eqref{eq:two-query-vector-errors} gives
\begin{equation}
\|\ket{\Psi_{(0,0,0)}}-\ket{0,0,0}\ket{b_3}\|
\le56\varepsilon^{1/4}.
\end{equation}
Applying the pure-state trace-distance bound
and contractivity under partial trace, we find
\begin{equation}
D(\ketbra{b_3}{b_3},\sigma_3)
\le56\varepsilon^{1/4}.
\end{equation}
Finally, every tested three-round list has a
conditional memory vector within
$4\varepsilon^{1/4}$ of $\ket{b_3}$ by
\eqref{eq:tested-memory-error}. The triangle
inequality therefore gives
\begin{align}
D(\ketbra{\phi_z}{\phi_z},\sigma_3)
&\le64\varepsilon^{1/4},
\qquad z\in\mathcal Z_3(j),
\end{align}
proving \eqref{eq:three-query-distance}.

In both cases, the reference state $\sigma_s$
is obtained from the all-reference input
$\ket0^{\otimes s}$ without conditioning on
any measurement outcome. Since the initial
memory and the sequential isometries are
independent of the destination, so is $\sigma_s$.
\end{proof}

\subsection{Verification with one system retained}

The theorems above require the returned queries to pass their
ideal-state projections, which in the routing protocol must be inferred
from tests. The difficulty is that the output must be retained without
being measured. The verifier therefore receives two systems and, as in
adversarial state verification~\cite{ZhuHayashi2019}, randomly selects
one to test and retains the other upon acceptance. Since the two
systems may be correlated, passing a test on one does not immediately
guarantee that the other is in its target state. The following lemma
shows that the rejection probability nonetheless controls both the
weight outside the joint target subspace and the probability that the
verifier accepts while the retained system would fail its target test.

\begin{lemma}\label{thm:helper-certification}
Let $\rho$ be a quantum state on four systems $O_1,O_2,Q,F$.
For each $X\in\{O_1,O_2,Q,F\}$, let $\Pi_X$ be a
projector acting on $X$, with identity operators
on the remaining systems left implicit.

The verifier first performs the two-outcome POVM
$\{\Pi_F,I-\Pi_F\}$ on $F$ and rejects if the
second outcome occurs. Otherwise, the verifier
chooses $K\in\{O_1,O_2\}$ uniformly at random,
independently of the supplied state, and performs
the POVM $\{\Omega_K,I-\Omega_K\}$ on $KQ$.
The verifier accepts on outcome $\Omega_K$ and
retains the other system $\bar K$ without measuring it.

Suppose that the measurements on $KQ$ accept their
respective target subspaces with certainty,

\begin{equation}
\Omega_K\Pi_Q\Pi_K=\Pi_Q\Pi_K,
\qquad K\in\{O_1,O_2\},
\end{equation}

and that there exist $\lambda,\mu\in(0,1]$
such that

\begin{align}
I-\Omega_K
&\ge\lambda(I-\Pi_Q\Pi_K),\nonumber\\
I-\Omega_K
&\ge\mu(I-\Pi_K),
\qquad K\in\{O_1,O_2\}.
\label{eq:helper-gap-assumptions}
\end{align}

The first inequality bounds the rejection effect
outside the joint target subspace of $KQ$, while
the second bounds it outside the target subspace
of $K$ alone. Since $\Pi_Q\Pi_K\le\Pi_K$, the
first inequality implies the second with
$\mu=\lambda$, although a larger value of $\mu$
may be available.

Then the verification procedure accepts every
state supported on $\Pi_{O_1}\Pi_{O_2}\Pi_Q\Pi_F$
with certainty, and its rejection effect satisfies

\begin{equation}
I-\frac12\Pi_F(\Omega_{O_1}+\Omega_{O_2})
\ge\frac{\lambda}{2}
(I-\Pi_{O_1}\Pi_{O_2}\Pi_Q\Pi_F).
\label{eq:helper-full-target}
\end{equation}

Furthermore, let $\mathrm{fail}_{\bar K}$
denote the failure outcome of a hypothetical
measurement $\{\Pi_{\bar K},I-\Pi_{\bar K}\}$
on the retained system after acceptance.
Then
\begin{equation}
\Pr(\mathrm{accept}\wedge\mathrm{fail}_{\bar K})
\le\frac{\Pr(\mathrm{reject})}{\mu}.
\label{eq:helper-output-error}
\end{equation}
Both inequalities remain valid when the supplied
state is correlated with an arbitrary reference
system on which the verifier acts trivially.
\end{lemma}

\begin{proof}
We first establish the rejection bound for the
joint target subspace. By assumption, the
measurement with effect $\Omega_{O_1}$ accepts every
state supported on $\Pi_Q\Pi_{O_1}$, while the
measurement with effect $\Omega_{O_2}$ accepts every
state supported on $\Pi_Q\Pi_{O_2}$. Together with
the measurement on $F$, this implies that the
complete verification procedure accepts every
state supported on $\Pi_{O_1}\Pi_{O_2}\Pi_Q\Pi_F$
with certainty.

Since the verifier chooses between $O_1$ and $O_2$
with equal probability, the rejection effect
of the complete procedure can be written as

\begin{equation}
I-\frac12\Pi_F(\Omega_{O_1}+\Omega_{O_2})
=I-\Pi_F+
\frac12\Pi_F
\bigl[(I-\Omega_{O_1})+(I-\Omega_{O_2})\bigr].
\label{eq:helper-rejection}
\end{equation}

The first term accounts for rejection by the
measurement on $F$, while the second accounts
for rejection by the randomly selected
measurement on $KQ$ after the first test passes.

Using the first inequality in
\eqref{eq:helper-gap-assumptions}, we obtain

\begin{align}
&(I-\Omega_{O_1})+(I-\Omega_{O_2})
\nonumber\\
&\quad\ge
\lambda\bigl[
(I-\Pi_Q\Pi_{O_1})+(I-\Pi_Q\Pi_{O_2})
\bigr].
\end{align}

The projectors $\Pi_Q\Pi_{O_1}$ and $\Pi_Q\Pi_{O_2}$
commute, and their product is
$\Pi_{O_1}\Pi_{O_2}\Pi_Q$. For any two commuting
projectors $P_1$ and $P_2$,

\begin{equation}
(I-P_1)+(I-P_2)\ge I-P_1P_2.
\end{equation}

Consequently,

\begin{equation}
(I-\Omega_{O_1})+(I-\Omega_{O_2})
\ge\lambda(I-\Pi_{O_1}\Pi_{O_2}\Pi_Q).
\end{equation}

Substituting this bound into
\eqref{eq:helper-rejection} gives

\begin{align}
&I-\frac12\Pi_F(\Omega_{O_1}+\Omega_{O_2})
\nonumber\\
&\quad\ge I-\Pi_F+
\frac{\lambda}{2}\Pi_F
(I-\Pi_{O_1}\Pi_{O_2}\Pi_Q)
\nonumber\\
&\quad\ge\frac{\lambda}{2}
(I-\Pi_{O_1}\Pi_{O_2}\Pi_Q\Pi_F),
\end{align}

where the last inequality follows from
$\lambda\le1$ and the commutativity of the
target projectors. This proves
\eqref{eq:helper-full-target}.

We next consider the probability that the
verifier accepts while the retained system
fails its target test. When $K=O_1$, the
verifier measures $O_1Q$ and retains $O_2$,
whereas for $K=O_2$, the verifier measures
$O_2Q$ and retains $O_1$. In either case,
the verification measurements act trivially
on the retained system. Its hypothetical
target measurement therefore commutes
with the preceding measurements.

Averaging over the two possible choices
of $K$, the joint probability of acceptance
and failure of the retained system is

\begin{align}
&\Pr(\mathrm{accept}\wedge\mathrm{fail}_{\bar K})
\nonumber\\
&\quad=\frac12\Tr\Bigl[
\Pi_F\bigl(
\Omega_{O_1}(I-\Pi_{O_2})
+\Omega_{O_2}(I-\Pi_{O_1})
\bigr)\rho
\Bigr].
\label{eq:helper-retained-probability}
\end{align}

Since $\Omega_{O_1}$ and $\Omega_{O_2}$ are POVM
effects, they satisfy $0\le\Omega_K\le I$.
Moreover, $\Omega_{O_1}$ commutes with $\Pi_{O_2}$
and $\Omega_{O_2}$ commutes with $\Pi_{O_1}$,
as they act on disjoint systems.
We therefore have

\begin{align}
&\Pr(\mathrm{accept}\wedge\mathrm{fail}_{\bar K})
\nonumber\\
&\quad\le\frac12\Tr\Bigl[
\Pi_F\bigl(
(I-\Pi_{O_1})+(I-\Pi_{O_2})
\bigr)\rho
\Bigr].
\label{eq:helper-retained-upper}
\end{align}

To relate this probability to the rejection
probability, we use the second inequality in
\eqref{eq:helper-gap-assumptions}. It implies
that the rejection effect of the measurement
on $KQ$ is bounded below by
$\mu(I-\Pi_K)$. Applying this inequality
to \eqref{eq:helper-rejection} gives

\begin{align}
&I-\frac12\Pi_F(\Omega_{O_1}+\Omega_{O_2})
\nonumber\\
&\quad\ge I-\Pi_F+
\frac{\mu}{2}\Pi_F
\bigl[(I-\Pi_{O_1})+(I-\Pi_{O_2})\bigr]
\nonumber\\
&\quad\ge\frac{\mu}{2}\Pi_F
\bigl[(I-\Pi_{O_1})+(I-\Pi_{O_2})\bigr].
\end{align}

Taking the expectation value in
$\rho$, we obtain

\begin{align}
\Pr(\mathrm{reject})
&\ge\frac{\mu}{2}\Tr\Bigl[
\Pi_F\bigl(
(I-\Pi_{O_1})+(I-\Pi_{O_2})
\bigr)\rho
\Bigr]
\nonumber\\
&\ge\mu\,
\Pr(\mathrm{accept}\wedge\mathrm{fail}_{\bar K}),
\end{align}

where the last inequality follows from
\eqref{eq:helper-retained-upper}. Hence,
\begin{equation}
\Pr(\mathrm{accept}\wedge\mathrm{fail}_{\bar K})
\le\frac{\Pr(\mathrm{reject})}{\mu},
\end{equation}
proving \eqref{eq:helper-output-error}.

Finally, all the inequalities used in the
proof are operator inequalities. They remain
valid after tensoring with the identity
on an additional reference system, so
the conclusions hold even when the supplied
state is correlated with an external
quantum system.
\end{proof}

\section{Honest routing subroutines}
\label{app:routing-models}\label{app:routing-targets}

This appendix specifies the honest operations by which a quantum
router or repeater establishes entanglement with a selected client.
Although the two implementations use different resources, they produce
the same corrected replies, so a single security analysis covers both.
We first define these ideal output states and the role of the public
message in the corrections, and then show how coherent routing and
coherent entanglement swapping realize them and act on a superposed
query.

\subsection{Ideal output states}

Consider one call and omit its index. Alice sends the address $A$;
after the call Alice holds the data register $R$ and client $k$ holds
$C^{(k)}$, with $L$ qubits in each register. Both architectures use
Bell pairs between Bob and the clients, but they differ in the origin
of $R$. In the router, Bob prepares $R$ locally, whereas in the
repeater Alice initially holds it as the Alice-side share of the Bell pairs with
Bob, so only the repeater needs an Alice--Bob link.

Each call ends with a classical message $\lambda$ that Bob broadcasts
to all endpoints. Its contents and length depend on the implementation,
but in both implementations the message specifies an address-controlled
correction by Alice and local Pauli-frame updates on the endpoint data.
These corrections put the addressed pairs in the standard Bell state
and map all reference-branch data registers to $\ket0^{\otimes L}$, so
that for each computational-basis address the corrected reply
conditioned on a valid message is
\begin{align}
 \ket{\psi_k}
 &=\ket k_A\ket{\Phi_d^+}_{RC^{(k)}}
   \bigotimes_{\ell\ne k}\ket0_{C^{(\ell)}}^{\otimes L},
 &&1\le k\le N,
 \label{eq:model-plain-target}\\
 \ket{\psi_0}
 &=\ket0_A\ket0_R^{\otimes L}
   \bigotimes_{\ell=1}^N\ket0_{C^{(\ell)}}^{\otimes L}.
 \label{eq:model-reference-target}
\end{align}
These corrected output states are independent of $\lambda$. A
superposed query requires more: the probability of each message must
also be independent of the address, which fixes the magnitude of its
amplitude across address branches, and the corrections must make the
phases agree as well.

\subsection{Router subroutine}\label{app:router-model}

We first consider a router that prepares Alice's data register
locally. Bob shares $L$ Bell pairs with each client and can coherently
exchange the locally held halves of a selected link with the outgoing register $R$.
For a nonzero address $k$, the exchange establishes
$\ket{\Phi_d^+}_{RC^{(k)}}$; for the reference address $0$, no client
link is selected. To preserve the coherent superposition, however, Bob
must also remove the correlations between the address and the
registers that remain in Bob's laboratory.

To remove these correlations without an additional local Bell pair, Bob prepares $R$ in a uniformly sampled computational-basis state $\ket r$, where $r\in\{0,1\}^L$. Conditioned coherently on address
$k\ge1$, Bob swaps $R$ with the local halves of the Bell pairs shared with client $k$
and applies $H^{\otimes L}$ to the selected local port; on address $0$ neither operation is applied. Bob measures all client ports in the computational basis,
obtaining $b_i\in\{0,1\}^L$ for each client $i$, broadcasts
$\lambda=(r,b_1,\ldots,b_N)$, and returns $A,R$ to Alice. On the
address-$k$ branch the measurement contributes the sign
$(-1)^{r\cdot b_k}$, where the inner product is modulo two. Alice removes
this sign by the address-controlled phase $(-1)^{r\cdot b_k}$. The port
outcomes have equal magnitudes for all addresses, and no
address-dependent quantum system remains in Bob's laboratory.

The public record also specifies local Pauli corrections. Each client
applies the bit-flip Pauli that maps the computational-basis state
labeled by its port outcome to $\ket0^{\otimes L}$, without
measuring its data. Alice applies the corresponding Pauli to $R$, using the outcome $r$ on address $0$ and $b_k$ on address $k\ge1$. The correction is controlled coherently by the address. On the addressed branch these matching
corrections preserve the Bell pairs; on the other branches they reset
the data registers to $\ket0^{\otimes L}$. The clients use only the
public record, not the private destination. Together with the phase
correction, these operations give Eqs.~\eqref{eq:model-plain-target}
and~\eqref{eq:model-reference-target} for every message.

\begin{algorithm}[H]
\caption{Honest router subroutine}\label{alg:router-call}
\KwIn{Alice's address $A$, a local outgoing $L$-qubit register,
Bell pairs shared by Bob with every client, and a fixed deadline.}
\KwOut{Returned address and data register, public message $\lambda$,
or a failed call.}
Bob prepares $R=\ket r$ with uniform $r\in\{0,1\}^L$; on address
$k>0$ Bob coherently swaps $R$ with port $k$ and applies
$H^{\otimes L}$ to that port (doing neither on address $0$)\;
Bob measures every port in the computational basis, obtaining
$b_1,\ldots,b_N$, broadcasts $\lambda=(r,b_1,\ldots,b_N)$,
and returns $A,R$ by the deadline\;
Alice removes the recorded address-dependent phase and applies the
corresponding address-controlled Pauli correction on $R$; every client
applies the Pauli correction determined by its port outcome, yielding
the fixed states of
Eqs.~\eqref{eq:model-plain-target} and
\eqref{eq:model-reference-target}\;
\end{algorithm}

In this realization, the uniformly sampled preparation supplies $L$
public bits and the measured client ports supply $NL$ more, and every
possible message has probability $2^{-(N+1)L}$ for every address. The
public message thus reveals no address information in the honest
implementation, and the phase correction removes any relative phase
between address branches for each message.

\subsection{Repeater subroutine}\label{app:repeater-model}

In the repeater, Alice holds $R$ throughout the call; it is initially
the Alice-side share of $L$ Alice--Bob Bell pairs, and Bob also holds one qubit of
each Bell pair shared with a client. On a nonzero address $k$, the
repeater connects the two links by entanglement
swapping~\cite{Zukowski1993}, while for address $0$ it does not
establish a connection. Since the address may be superposed, the
selection of the Bell-measurement inputs must be coherent, so that the
address is not measured in the process.

As in controlled teleportation~\cite{MiguelRamiroPirkerDur2021},
coherently controlled swaps place the appropriate link ends into a
fixed Bell-measurement device, whose two input ports are initially
$\ket0\ket+$, with $\ket+=(\ket0+\ket1)/\sqrt2$. For address
$k>0$, Bob exchanges these inputs with the Bob-side Alice-link end and the
client-$k$ link end, in that order; no swap is performed for address $0$.
This input makes every Bell outcome equally likely on the reference
branch. We use a real Bell-state convention
$\ket{\beta_\mu}=(I\otimes P_\mu)\ket{\Phi^+}$, with fixed one-qubit
Pauli representatives $P_\mu$ phased so that
$\braket{\beta_\mu}{0,+}=1/2$ for every outcome. On the addressed
branch, entanglement swapping produces $\ket{\beta_\mu}$ on the
corresponding qubits in Alice's and the selected client's data
registers with the same amplitude. Alice applies the corresponding
$P_\mu$ to $R$, coherently controlled on a nonzero address. Using these
fixed representatives, rather than their adjoints, is important:
a change of Pauli phase could introduce a relative phase between the
addressed and reference branches.

On address $k>0$, Bob applies a Hadamard to the remaining Alice-link
end, and then measures that end and all remaining client ports in the
computational basis. On address $0$ the measurement uses no such
Hadamard. Write $a$ and $b_i$ for the respective outcomes; the message
$\lambda$ contains $\mu,a,b_1,\ldots,b_N$ (componentwise over $L$
pairs). All message strings have the same amplitude magnitude across
addresses. Each client applies the bit-flip Pauli determined by its
recorded port outcome $b_i$. Alice applies the Bell correction $P_\mu$
followed by the matching port-outcome Pauli on address $k>0$, or the
Pauli determined by $a$ on address $0$, with these operations coherently
controlled by the address. With the fixed outcome phases, the
corrections preserve the addressed Bell pairs and reset the remaining
data to $\ket0^{\otimes L}$ without introducing a relative phase.
The repeater thus produces the same corrected targets as the router,
with no extra quantum communication.

\begin{algorithm}[H]
\caption{Honest repeater subroutine}\label{alg:repeater-call}
\KwIn{Alice's address $A$, Bell pairs shared by Alice and Bob with
Alice's share in $R$, Bell pairs shared by Bob with every client,
and a fixed deadline.}
\KwOut{Returned address, public message $\lambda$, or a failed call.}
Bob prepares $\ket0\ket+$ at the Bell-device inputs. For address
$k>0$, Bob coherently swaps these with the Alice-link and client-$k$
ends, respectively; for address $0$, no swap is performed\;
Bob Bell-measures the device inputs, obtaining $\mu$, and applies $H$
to the remaining Alice-link end on address $k>0$, then measures it and
all remaining client ports in the computational basis, obtaining
$a,b_1,\ldots,b_N$; Bob broadcasts
$\lambda=(\mu,a,b_1,\ldots,b_N)$ and returns $A$\;
On address $k>0$, Alice applies $P_\mu$ on $R$, followed by the
Pauli determined by $b_k$; on address $0$, Alice uses the Pauli
determined by $a$. These corrections are controlled coherently on the
address, while each client applies its record-dependent Pauli,
yielding the fixed states of
Eqs.~\eqref{eq:model-plain-target} and
\eqref{eq:model-reference-target}\;
\end{algorithm}

Every Bell measurement has four equally likely outcomes per qubit
pair, and the additional port measurements have the same distribution
on every address. The complete message has $(N+3)L$ bits, and every
value occurs with probability $2^{-(N+3)L}$, whereas the router message
has $(N+1)L$ bits, with every value occurring with probability
$2^{-(N+1)L}$. In both architectures, the length and probability
distribution of the message are fixed and do not depend on the
addressed client.

\subsection{Superposed queries}

The two subroutines therefore act in the same way on a superposed
query. For each valid public message, Bob's remaining state is
independent of the address in both, and the corrected basis replies
have the same complex amplitude across address branches: the
address-independent outcome probabilities give equal magnitudes, and
the corrections make the phases agree. The common amplitude therefore
factors out of the superposition and, after normalization, contributes
at most a global phase. For an arbitrary address input
$\ket\xi_A=\sum_{k=0}^N\xi_k\ket k_A$, the two implementations thus
realize the same corrected map,
\begin{equation}
 \sum_{k=0}^N\xi_k\ket k_A
 \longmapsto
 \sum_{k=0}^N\xi_k\ket{\psi_k},
 \label{eq:model-common-reply-map}
\end{equation}
conditioned on any valid public message. Since the states on the
right have orthogonal address labels, the map preserves inner
products. In particular, the superposed query produces
\begin{equation}
 \frac{\ket{\psi_j}+\ket{\psi_0}}{\sqrt2}
 =\ket{\Psi_j}_{ARC^{(j)}}
 \bigotimes_{\ell\ne j}\ket0_{C^{(\ell)}}^{\otimes L},
 \label{eq:model-superposed-factorization}
\end{equation}
with $\ket{\Psi_j}$ defined by
Eq.~\eqref{eq:main-superposed-reply}. The unselected clients factor
from the coherent state. They apply the public corrections but need
not perform any verification tests.

These transformations characterize only the honest subroutines. A
dishonest Bob may deviate arbitrarily, using coherent operations on Bob's
links and memory across all three calls, so the states above specify
what the endpoints verify; they are not assumptions about the state
actually supplied by a dishonest Bob.

\section{Verification protocol}\label{app:physical-verification}

This appendix gives the complete verification protocol and derives
the bounds it implies. Alice chooses the helper only after Bob has
fixed all three replies and either tests its Bell correlations directly
or uses it to teleport the selected client's share of the superposed
reply to Alice's laboratory. If the checks pass, Alice and the selected
client keep the other plain reply without measuring its data registers.
We show that the rejection probability bounds both the deviation from
the ideal tested subspace and the error in the retained state.

All tests act on corrected registers. The public message $\lambda_s$
for call $s$ tells Alice and the clients which local corrections to
apply, after which the ideal data registers in the reference branch are
in $\ket0^{\otimes L}$. Alice and Charlie then test their corrected registers; the other
clients need not take part in verification.

\subsection{Query order and choice of helper}

Fix the destination $j$ and call the selected client Charlie. Alice
chooses the position of the superposed query uniformly among the three
calls and sends plain queries in the other two positions. After all
three calls succeed and the replies are fixed, Alice chooses the helper
uniformly from the two plain replies and sets the other aside, so this
choice is independent of the state Bob supplied, including any
correlations among the replies. Alice independently chooses the direct
test with probability $2/3$ or the teleportation test with probability
$1/3$, and also samples a Pauli string $P$ uniformly and
independently from $\mathcal P_L=\{I,X,Y,Z\}^{\otimes L}$.

Alice then announces the position of the superposed query, the
position of the helper, the chosen test, and the Pauli string; the two
announced positions also identify the remaining plain reply. Through
the secure classical communication channel, Alice notifies Charlie of
the test and receives Charlie's measurement outcome: one bit in the direct
test, or $2L$ Bell-outcome bits in the teleportation test. 

The secure channel transmits the verification messages reliably, and
Bob has no access to their contents, to the identity of the client
contacted, or to destination-dependent channel metadata. Alice's public
announcements and decision use the fixed public schedule of
Sec.~\ref{sec:main-model}. Bob sees these announcements and Alice's final
decision, as well as the routing records. If any routing call fails, Alice sends
no further queries and announces rejection. Except for the routing records and final acceptance decision, the
public announcements are sampled independently of the destination.

The algorithm below collects these steps, using the honest routing
subroutines of Appendix~\ref{app:routing-models} and their corrections.
It describes the honest protocol only; in the security analysis, Bob may
generate the replies and public records by an arbitrary coherent
strategy across the three calls.

\begin{algorithm}[H]
\small
\caption{Three-query routing and verification}\label{alg:three-query}
\KwIn{A destination $j$ among $N$ clients, link registers supplied
by Bob for three calls, one of the two routing subroutines,
fixed reply deadlines, and a secure classical communication channel
between Alice and the chosen client, hidden from Bob.}
\KwOut{Rejection or the unmeasured data registers of the remaining
plain reply, containing $L$ Bell pairs shared by Alice and client $j$
with honest routing.}
Use $\ket{\Phi_d^+}=\ket{\Phi^+}^{\otimes L}$ and the Bell
basis $\ket{\beta_\mu}=(I\otimes P_\mu)\ket{\Phi^+}$,
$(P_{00},P_{01},P_{10},P_{11})=(I,Z,X,XZ)$.
The chosen client Charlie receives Alice's verification messages over
the secure classical channel; no other client participates\;
Alice samples the superposed-query position $t$ uniformly from
$\{1,2,3\}$, prepares $\ket{j_+}$ in $A_t$ and $\ket j$ in
the other two address registers\;
\For{$s=1,2,3$}{
 Alice sends $A_s$ to Bob, who performs the selected routing
 subroutine and returns $A_s$ (and $R_s$ in the router),
 broadcasting the message $\lambda_s$\;
 \If{the call or record is missing, late, malformed, or inconsistent}{
  Send no further queries, announce rejection, and terminate\;
 }
 Alice and every client apply the local corrections specified by
 $\lambda_s$, leaving the corrected endpoint systems isolated
 from Bob's later operations\;
}
Alice chooses the helper uniformly and sets aside the other plain reply.
Independently, Alice selects the direct test with probability $2/3$ or the
teleportation test with probability $1/3$, samples
$P\in\mathcal P_L=\{I,X,Y,Z\}^{\otimes L}$ uniformly, and announces
the superposed and helper positions, the chosen test, and $P$\;
Alice contacts only Charlie through the secure classical channel and
checks both plain addresses against $\ket j$; the unselected clients
perform no verification tests and send no reports\;
\eIf{direct test}{
 Alice and client $j$ each measure $P$ on their share of the helper,
 obtaining outcomes $a$ and $c$, respectively. Charlie sends $c$ to
 Alice through the secure classical channel. Alice checks that $ac=(-1)^{\#Y(P)}$\;
}{
 Client $j$ performs a Bell measurement on each pair of corresponding
 qubits in its registers for the superposed reply and the helper.
 Charlie sends Alice the $2L$ outcome bits through their secure
 classical channel.
 Alice applies $\bigotimes_{\ell=1}^L P_{\nu_\ell}^{\dagger}$ to
 the locally held half of the helper, then projects that register with
 the superposed address and data register onto $\ket{\Psi_j}$
 of Eq.~\eqref{eq:main-superposed-reply}\;
}
Alice accepts exactly when all checks pass. Alice and client $j$
then discard the helper and superposed replies, retaining the data
registers of the other plain reply without measuring them\;
\end{algorithm}

\subsection{Direct and teleportation tests}

In this section, we apply Lemma~\ref{thm:helper-certification} to the two verification tests, which use local operations and classical communication~\cite{Chitambar2014}. Fix a destination $j$ and a valid public routing record. In the notation of the lemma, $O_1$ and $O_2$ contain Alice's and Charlie's data registers from the two plain replies, while $Q$ contains the address and both data registers of the superposed reply. The system $F$ consists of the two plain address registers. All other endpoint registers and Bob's memory are part of the reference system on which the verifier acts trivially.

The target projectors $\Pi_{O_1}$ and $\Pi_{O_2}$ select
$\ket{\Phi_d^+}$ on their respective systems, while $\Pi_Q$
selects $\ket{\Psi_j}$ of Eq.~\eqref{eq:main-superposed-reply}.
The projector $\Pi_F$ checks that both plain addresses equal $\ket j$.
Since this check acts on registers disjoint from the two verification tests, it commutes with both and can be placed first when applying the lemma. The helper system $K$ is either $O_1$ or $O_2$, and $\bar K$ denotes the retained data registers.

In the direct test, Alice and Charlie each measure the sampled $P$ on
their share of the helper to check a stabilizer correlation
~\cite{PallisterLindenMontanaro2018}. The rule $ac=(-1)^{\#Y(P)}$ selects the
$(-1)^{\#Y(P)}$ eigenspace of $P\otimes P$, so the acceptance
projector for a fixed $P$ is $(I+(-1)^{\#Y(P)}P\otimes P)/2$.
The target projector on the $L$ Bell pairs has the expansion
\begin{equation}
 \Pi_K=\frac{1}{4^L}\sum_{P\in\mathcal P_L}
 (-1)^{\#Y(P)}P\otimes P.
\end{equation}
Averaging the acceptance projector over the uniform choice of $P$
thus gives $(I+\Pi_K)/2$, with a gap of $1/2$.

In the teleportation test, Charlie performs a Bell measurement on each
pair of corresponding qubits in Charlie's registers for the superposed reply
and the helper and sends the outcomes privately to Alice. For the
outcomes $\nu_1,\ldots,\nu_L$ in the Bell basis of
Appendix~\ref{app:repeater-model}, Alice applies
$\bigotimes_{\ell=1}^L P_{\nu_\ell}^{\dagger}$ to Alice's half of the
helper~\cite{Bennett1993}. The corrected helper register takes the place of Charlie's data register in the superposed reply. Alice can therefore test $\ket{\Psi_j}$ locally, using the corrected helper, the superposed address, and Alice's data register from that reply. One implementation reverses the preparation of $\ket{\Psi_j}$, measures these registers in the computational basis, and checks for the all-zero outcome.

This test has a projective acceptance effect. For each Bell outcome,
conjugating Alice's target projector by the
inverse of the local unitary correction gives the acceptance projector
on Alice's registers before correction. Its tensor product with
Charlie's Bell projector gives the joint acceptance effect for
that outcome. Charlie's projectors are mutually orthogonal, so
summing the joint effects gives a projector.

We next compare this projector with $\Pi_Q$ on the ideal-helper
subspace. When the helper is ideal, corrected teleportation acts as the identity channel on Charlie's share of the superposed reply, preserving its correlations with the other registers. On every state supported on $\Pi_K$,
the teleportation test has the same acceptance probability as
$\Pi_Q$. The compression of the acceptance projector to the range
of $\Pi_K$ therefore equals $\Pi_K\Pi_Q$. Since $\Pi_K$ and $\Pi_Q$
act on disjoint registers, the compression acts as the identity
on the range of $\Pi_K\Pi_Q$ and as zero on the range of
$\Pi_K(I-\Pi_Q)$. For a projective test, the rejection and acceptance
probabilities are the squared norms of the rejected and accepted
components. The rejected component vanishes on the first subspace,
and the accepted component vanishes on the second. The teleportation
test therefore fixes the first subspace and annihilates the second.
By self-adjointness, it preserves their orthogonal complement
$I-\Pi_K$.

The direct test acts as a scalar on each of these three subspaces.
They are therefore invariant under the combined acceptance effect
$\Omega_K$ of Lemma~\ref{thm:helper-certification}. Both tests
accept with certainty on $\Pi_K\Pi_Q$. On $\Pi_K(I-\Pi_Q)$ the
direct test accepts and the teleportation test rejects with
certainty, giving rejection probability $1/3$. On $I-\Pi_K$ the
direct test accepts with probability $1/2$, and the teleportation
test accepts with probability at most one. The rejection probability
there is at least $(2/3)(1/2)=1/3$. Combining the bounds on the three
subspaces gives

\begin{equation}
 I-\Omega_K\ge \tfrac13(I-\Pi_K\Pi_Q).
 \label{eq:physical-verifier-gap}
\end{equation}

Since $\Pi_K\Pi_Q\le\Pi_K$, Eq.~\eqref{eq:physical-verifier-gap}
also bounds the rejection effect below by $\tfrac13(I-\Pi_K)$.
The lemma therefore applies with $\lambda=\mu=1/3$.

To choose the test probabilities, consider a direct test with
probability $q$. The rejection bounds on the two subspaces outside
the target are $1-q$ and $q/2$, respectively, so the joint
verification gap is at least $\min\{q/2,1-q\}$. This lower bound
is maximized at $q=2/3$, where the two terms agree.

For fixed destination $j$ and superposed-query position $t$, let $\rho$ be the state after routing, including the classical records and any failure flag. In a valid public-record
sector write $\Pi=\Pi_{O_1}\Pi_{O_2}\Pi_Q\Pi_F$ for the projector
onto the ideal tested subspace, with the identity on the unselected
clients' registers and Bob's memory; set $\Pi=0$ on failed calls.
Lemma~\ref{thm:helper-certification} gives

\begin{equation}
\begin{aligned}
1-\Tr(\Pi\rho)
&\le 6\Pr(\mathrm{reject}\mid J=j,t),\\
\Pr(\mathrm{accept}\wedge\mathrm{fail}_O\mid J=j,t)
&\le 3\Pr(\mathrm{reject}\mid J=j,t).
\end{aligned}
\label{eq:physical-certification-bounds}
\end{equation}

A failed call causes rejection and has zero support on $\Pi$, so
both inequalities include unsuccessful calls. Averaging the second
over the three orders gives Eq.~\eqref{eq:main-security-bounds}
for each destination. Appendix~\ref{app:destination-privacy} uses
the first inequality for each order separately. With honest routing
and ideal links, the reply lies in the target subspace, so the
tests always pass and Alice and Charlie retain the Bell pairs from
the other plain reply.

For fixed $j$ with $\Pr(\mathrm{accept}\mid J=j)>0$, let
$\rho_{\mathrm{out}}$ be the normalized accepted state on the
retained pair $O$ and all remaining systems, including Bob's memory.
The gentle operator lemma~\cite{Winter1999,Wilde2017}, the rank-one
property of $\Pi_O$, and the triangle inequality give
\begin{equation}
 D\bigl(\rho_{\mathrm{out}},
 \Pi_O\otimes\Tr_O\rho_{\mathrm{out}}\bigr)
 \le 2\sqrt{\Pr(\mathrm{fail}_O\mid \mathrm{accept},J=j)}
 \le 2\sqrt{\frac{3\Pr(\mathrm{reject}\mid J=j)}
                  {\Pr(\mathrm{accept}\mid J=j)}}.
 \label{eq:physical-output-decoupling}
\end{equation}
Thus a low rejection probability guarantees that the retained
registers are close to ideal Bell pairs and nearly uncorrelated
with Bob and the remaining systems.

\section{Proof of destination privacy}\label{app:destination-privacy}

In this section, we prove that a small rejection probability limits the information Bob can obtain about the destination. We first use the verification estimate to bound the disturbance of the returned addresses after a change of basis. The sequential information--disturbance result then controls Bob's state on accepted runs.

\begin{theorem}\label{thm:quantitative-routing}
Consider either three-query protocol of Sec.~\ref{sec:main-protocol}
under the assumptions of Sec.~\ref{sec:main-model}, with a uniform
destination and overall rejection probability
$\varepsilon=\Pr(\mathrm{reject})$. For every coherent strategy of
Bob, the following bounds hold, with the first valid for each $j$.
\begin{equation}
\begin{gathered}
\Pr(\mathrm{accept}\wedge\mathrm{fail}_O\mid J=j)
\le 3\Pr(\mathrm{reject}\mid J=j),\\
\frac1N\sum_{j=1}^N D\left(\widetilde\rho_B^{(j)},\widetilde\rho_B\right)
\le 270\varepsilon^{1/4}.
\end{gathered}
\label{eq:quantitative-bounds}
\end{equation}
The accepted ensemble also satisfies
\begin{equation}
 \Pr(\mathrm{accept})\,\chi_{\mathrm{acc}}
 \le 540\varepsilon^{1/4}\log_2 N.
 \label{eq:appendix-holevo-bound}
\end{equation}

For honest links and routing the protocol accepts with certainty
and retains $L$ Bell pairs.
\end{theorem}

\begin{proof}
The output bound and acceptance with certainty for ideal links and
honest routing follow from Appendix~\ref{app:physical-verification}.
For the privacy bound, fix Bob's strategy.

\subsection{Reduction to sequential queries}\label{app:physical-sequential}

The information--disturbance argument of QPQ relates the information
left in Bob's memory to how closely the returned queries preserve their
input states~\cite{Giovannetti2010}. Here the verification tests involve
Alice's and Charlie's data registers as well as the addresses. We first
show that their passing probabilities also control the address
registers, so that the QPQ argument applies.

Fix a destination $j$ and a superposed-query position $t$. Let
$\rho_{j,t}$ be the state after routing and $\Pi$ the projector onto
the ideal tested subspace, as in Appendix~\ref{app:physical-verification}.
Set $\delta=18\Pr(\mathrm{reject}\mid J=j)$. Since $t$ is uniform,
Eq.~\eqref{eq:physical-certification-bounds} gives
\begin{equation}
1-\Tr(\Pi\rho_{j,t})
\le6\Pr(\mathrm{reject}\mid J=j,t)
\le\delta.
\label{eq:privacy-ideal-weight}
\end{equation}

Consider one call and suppress its index. For each
$k=1,\ldots,N$, choose a unitary $V_k$ on $RC^{(k)}$ satisfying
\begin{equation}
 V_k\ket{\Phi_d^+}_{RC^{(k)}}
 =\ket0_R^{\otimes L}\ket0_{C^{(k)}}^{\otimes L}.
\end{equation}
Extend each $V_k$ by the identity on the other endpoint data
registers, set $V_0=I$, and define
\begin{equation}
 D=\sum_{k=0}^N\ketbra{k}{k}_A\otimes V_k,
 \label{eq:privacy-decoder}
\end{equation}
with the identity on unused address labels. This transformation
is independent of the destination and the public routing record.
For any state $\ket\chi$ of the unselected clients,
\begin{align}
 D\bigl(\ket k_A\ket{\Phi_d^+}_{RC^{(k)}}\ket\chi_{\bar k}\bigr)
 &=\ket k_A\ket0_{RC^{(k)}}\ket\chi_{\bar k},\\
 D\bigl(\ket{\Psi_k}_{ARC^{(k)}}\ket\chi_{\bar k}\bigr)
 &=\ket{k_+}_A\ket0_{RC^{(k)}}\ket\chi_{\bar k}.
\end{align}
Here $\ket0_{RC^{(k)}}$ is the all-zero state on the two data
registers. The identities also hold by linearity for correlations
with other systems. Applying the same transformation to each call
therefore maps the tested subspace into the ideal address subspace.
The change of basis can be inserted after a call and undone before
verification, since Bob no longer controls the returned registers.

We now describe the interaction in the sequential form used in the QPQ
argument. Purify the initial resources and dilate each call to an
isometry~\cite{Wilde2017,GutoskiWatrous2007}. Public routing outcomes
are represented by classical registers, with an inaccessible copy in
the dilation. If a call fails, we formally complete the remaining
rounds with fixed outputs and a failure flag; Alice sends no further
queries in the actual protocol. This completion is the same for all
destinations and query orders.

Let $W_s$ collect the endpoint data, Bob's memory, and the record,
failure, and purifying registers after call $s$. The returned addresses
are separate from $W_s$. The corrected, decoded calls are then described
by isometries $\widehat U_s:A_s\otimes W_{s-1}\to A_s\otimes W_s$
that leave earlier addresses and later inputs untouched. Their initial
state and operations are independent of $j$ and $t$.

Conjugating the state and the tested projector by the decoder leaves
Eq.~\eqref{eq:privacy-ideal-weight} unchanged. Let $z$ be the address
list for $j,t$ and $z^{[s]}$ its first $s$ entries. By Eq.~\eqref{eq:privacy-decoder}, the decoded tested subspace lies
in every ideal address-prefix subspace, so
\begin{equation}
\Tr\bigl[(\ketbra{z^{[s]}}{z^{[s]}}\otimes I)\rho_{j,t}\bigr]
\ge1-\delta,\qquad s=1,2,3.
\label{eq:privacy-prefix-weight}
\end{equation}
Later calls do not act on earlier returned addresses, so this is also
the passing probability after round $s$. The three possible orders
include both one-round queries $\ket j,\ket{j_+}$, both tested
length-two lists, and all three length-three lists. For $\delta<1$,
Eq.~\eqref{eq:privacy-prefix-weight} and
$1-\delta\ge(1-\delta)^s$ verify the hypotheses of
Theorem~\ref{thm:approximate-sequential-rigidity}. Its three-query
estimate gives
\begin{equation}
D(\ketbra{\phi_z}{\phi_z},\sigma_3)
\le64\delta^{1/4},
\label{eq:privacy-address-reference}
\end{equation}
where $\ket{\phi_z}$ is the normalized state of $W_3$ after
projecting onto the ideal returned addresses and $\sigma_3$ is the
reference obtained from three zero queries. The reference is independent of $j$, as in the original QPQ
argument. Any measurement or processing of this memory cannot increase
its distinguishing power. The next subsection transfers the estimate
to Bob's actual accepted view.

\subsection{Classical communication and acceptance}\label{app:accepted-transcript}

Let $\mathcal E_{j,t}$ be the completely positive, trace-nonincreasing
map that inverts the change of basis, performs verification, and
returns Bob's accepted state, including observable communication
and Bob's subsequent operations. Consider its action on
$\Pi\rho_{j,t}\Pi$. Write
\begin{equation}
\rho_{B,j,t}=\Tr_{\overline B}
(\Pi\rho_{j,t}\Pi).
\label{eq:privacy-projected-marginal}
\end{equation}
Here $B$ denotes Bob's quantum memory and public record at the end
of routing, and $\overline B$ contains the remaining registers,
including the endpoint systems, the honest record, the failure
flags, and the inaccessible registers of the dilation.

The projected state is supported on successful calls with valid
records. After tracing out the inaccessible registers carrying the
broadcast outcomes, it is diagonal in the routing record. For each
record, $\Pi$ has rank one on the tested registers of Alice and Charlie
but acts as the identity on the unselected clients' registers. The
tested registers therefore factor in their ideal state from all other
systems, even when Bob is correlated with the unselected clients. After
inverting the change of basis, verification accepts the projected state
with certainty.

For fixed query position $t$, Alice's public choices of helper, test,
and Pauli string have distributions independent of the destination.
Only Charlie communicates with Alice through their secure classical
channel, which is inaccessible to Bob, including the identity of the
client contacted. The unselected clients send no reports. Thus Bob's
view during verification consists of the routing record, private memory,
public announcements, and the final acceptance decision. On the
projected state, these public data are independent of the destination
once the routing record and memory have been fixed.

These properties define a channel $\mathcal C_t$ on Bob's routing
record and memory that appends the public verification choices and
acceptance flag, and includes any subsequent operations on Bob's systems. Because neither the secure classical exchange nor
its recipient is accessible to Bob, this channel is the same for every
destination. On invalid records, which have zero weight in
$\rho_{B,j,t}$, choose any trace-preserving action. Thus
\begin{equation}
\mathcal E_{j,t}(\Pi\rho_{j,t}\Pi)
=\mathcal C_t(\rho_{B,j,t}).
\label{eq:privacy-common-transcript}
\end{equation}
In particular, the reference for Bob's accepted state can be
taken to be $\mathcal C_t(\sigma_B^0)$, where $\sigma_B^0$ is the
marginal of $\sigma_3$ on Bob's routing record and memory.

The gentle operator lemma~\cite{Wilde2017} bounds the effect of replacing
$\rho_{j,t}$ by $\Pi\rho_{j,t}\Pi$. The bound also holds after
applying $\mathcal E_{j,t}$, since completing it with the
rejecting outcome gives a channel and restricting to its
accepting block cannot increase the trace norm.
Thus
\begin{equation}
D\bigl(\mathcal E_{j,t}(\rho_{j,t}),
        \mathcal E_{j,t}(\Pi\rho_{j,t}\Pi)\bigr)
\le\sqrt{1-\Tr(\Pi\rho_{j,t})}
\le\sqrt{\delta}.
\label{eq:privacy-actual-projected}
\end{equation}

For $\delta<1$, contractivity under partial trace bounds the
distance between Bob's normalized address-projected marginal and
$\sigma_B^0$ by Eq.~\eqref{eq:privacy-address-reference}.
Multiplying this marginal by its passing probability $p_z$ changes it by
$(1-p_z)/2$ in trace distance. The address projector is the sum
of $\Pi$ and an orthogonal remainder on $\overline B$. The cross
terms between these two projectors vanish under the partial
trace on $\overline B$, so replacing the address projection by
$\Pi$ subtracts a positive operator of trace
$p_z-\Tr(\Pi\rho_{j,t})$ from Bob's marginal. By the triangle
inequality,
\begin{equation}
\begin{aligned}
D(\rho_{B,j,t},\sigma_B^0)
&\le64\delta^{1/4}
  +\tfrac12[1-\Tr(\Pi\rho_{j,t})]\\
&\le64\delta^{1/4}+\tfrac{\delta}{2}.
\end{aligned}
\label{eq:privacy-projected-reference}
\end{equation}
With Eq.~\eqref{eq:privacy-common-transcript}, contractivity under
$\mathcal C_t$~\cite{Watrous2018} turns Eq.~\eqref{eq:privacy-projected-reference}
into a bound on the accepted state of the projected reply. Adding
Eq.~\eqref{eq:privacy-actual-projected} gives
\begin{align}
&D\bigl(\mathcal E_{j,t}(\rho_{j,t}),
         \mathcal C_t(\sigma_B^0)\bigr)
\nonumber\\
&\quad\le64\delta^{1/4}+\tfrac{\delta}{2}+\sqrt{\delta}
\nonumber\\
&\quad\le\tfrac{131}{2}\delta^{1/4}.
\label{eq:privacy-accepted-reference}
\end{align}
For $\delta\ge1$, the last bound follows from the distance
being at most one, since the accepted state has trace at most
one and the reference has trace one.

\subsection{Privacy bound}

Let $\widetilde\rho_B^{(j)}$ be Bob's subnormalized
accepted state averaged over the three orders at destination $j$.
The reference $\sigma_B=\frac13\sum_{t=1}^3\mathcal C_t(\sigma_B^0)$
has trace one and is independent of $j$. By convexity of trace
distance~\cite{Wilde2017}, Eq.~\eqref{eq:privacy-accepted-reference}
implies
\begin{equation}
D(\widetilde\rho_B^{(j)},\sigma_B)
\le\tfrac{131}{2}\bigl(18\Pr(\mathrm{reject}\mid J=j)\bigr)^{1/4}.
\label{eq:privacy-order-average}
\end{equation}
Define the averaged accepted state by
\begin{equation}
\widetilde\rho_B=\frac1N\sum_j\widetilde\rho_B^{(j)}.
\label{eq:privacy-averaged-states}
\end{equation}
Averaging the trace distances gives
\begin{equation}
\begin{aligned}
\frac1N\sum_j D(\widetilde\rho_B^{(j)},\widetilde\rho_B)
&\le\frac2N\sum_j D(\widetilde\rho_B^{(j)},\sigma_B)\\
&\le131(18\varepsilon)^{1/4}
\le270\varepsilon^{1/4}.
\end{aligned}
\label{eq:privacy-destination-average}
\end{equation}
The first inequality uses the triangle inequality through $\sigma_B$
and convexity for the marginal $\widetilde\rho_B$.
For the next inequality we used concavity of $x^{1/4}$ and
$\varepsilon=N^{-1}\sum_j\Pr(\mathrm{reject}\mid J=j)$.
This proves the trace-distance inequality in
Eq.~\eqref{eq:quantitative-bounds}.
To bound the information extracted from Bob's memory, put
$p=\Pr(\mathrm{accept})$ and consider the normalized block-diagonal
operators
$\Omega=N^{-1}\bigoplus_j(\widetilde\rho_B^{(j)}\oplus
\varepsilon)$ and
$\Sigma=N^{-1}\bigoplus_j(\widetilde\rho_B\oplus
\varepsilon)$.
The extra one-dimensional block represents rejection and makes both
operators normalized. Their trace
distance is the left side of Eq.~\eqref{eq:privacy-destination-average},
and $\Omega\le N\Sigma$. The quantum skew-divergence
inequality~\cite{Audenaert2014Skew} then gives
\begin{equation}
\begin{aligned}
 p\chi_{\mathrm{acc}}
 &\le D_{\mathrm{rel}}(\Omega\|\Sigma)
  \le \frac{N}{N-1}\log_2 N\,D(\Omega,\Sigma)\\
 &\le 540\varepsilon^{1/4}\log_2 N,
\end{aligned}
\label{eq:privacy-holevo-skew}
\end{equation}
where $D_{\mathrm{rel}}$ denotes the quantum relative entropy in bits.
The first inequality follows from
$D_{\mathrm{rel}}(\Omega\|\Sigma)
=p[\chi_{\mathrm{acc}}+\log_2 N-H(J\mid\mathrm{accept})]$
for $p>0$ (the case $p=0$ is trivial), where
$H(J\mid\mathrm{accept})$ is the Shannon entropy of the destination
conditioned on acceptance. The Holevo bound applies to any later measurement of Bob's
accepted memory.
\end{proof}

\end{document}